\documentclass[%
reprint,
superscriptaddress,
 amsmath,amssymb,
 aps,
]{revtex4-2}
\usepackage{graphicx}
\usepackage{dcolumn}
\usepackage{bm}
\usepackage[dvipsnames]{xcolor}
\usepackage{siunitx}

\begin{document}

\preprint{APS/123-QED}

\title{On-chip MEMS Accelerometer Enabled by Reconfigurable Anti-\(P\)-Pseudo-Hermitian Exceptional Points}



\author{Jianlei Zhao}
\thanks{These authors contributed equally to this work.}
\affiliation{Department of Mechanics and Engineering Science, Peking University, Beijing 100871, China}
\author{Kunfeng Wang}
\thanks{These authors contributed equally to this work.}
\affiliation{State Key Laboratory of Transducer Technology, The Aerospace Information Research Institute, Chinese Academy of Sciences, Beijing, China}
\author{Bingchen Zhu}
\affiliation{State Key Laboratory of Transducer Technology, The Aerospace Information Research Institute, Chinese Academy of Sciences, Beijing, China}
\affiliation{School of Electronics, Electrical and Communication Engineering, University of Chinese Academy of Sciences, Beijing, China}
\author{Honghua Qian}
\affiliation{Department of Mechanical and Aerospace Engineering, University of Missouri, Columbia, MO 65211, USA} 
\author{Xudong Zou}
\email[Corresponding author: ]{zouxd@aircas.ac.cn}
\affiliation{State Key Laboratory of Transducer Technology, The Aerospace Information Research Institute, Chinese Academy of Sciences, Beijing, China}
\affiliation{School of Electronics, Electrical and Communication Engineering, University of Chinese Academy of Sciences, Beijing, China}
\affiliation{School of Electronics and Integrated Circuits, Aerospace Information Technology University, Jinan, China}
\author{Guoliang Huang}
\email[Corresponding author: ]{guohuang@pku.edu.cn}
\affiliation{Department of Mechanics and Engineering Science, Peking University, Beijing 100871, China}

\date{\today}

\begin{abstract}
Exceptional points (EPs) provide a route to amplify weak perturbations through nonanalytic eigenfrequency splitting. However, their physical and theoretical translation into chip-scale sensors remains underexplored. In this letter, we develop an on-chip MEMS accelerometer that overcomes this limitation through digitally reconfigurable EPs governed by anti-\(P\)-pseudo-Hermitian dynamics. Experiments and theory show that acceleration-induced differential perturbations unfold the reconfigured EP into a square-root frequency splitting, producing nearly one order of magnitude larger spectral sensitivity than conventional linear resonant sensing in the weak-acceleration regime. We further uncover a perturbation-channel-selective response in which common-mode environmental perturbations primarily shift the spectral center, while the differential acceleration signal controls the splitting to leading order. These results advance non-Hermitian sensing toward practical chip-scale implementation by integrating reconfigurable EP physics with inertial enhanced sensing.

\end{abstract}
\maketitle
Recently, non-Hermitian exceptional point (EP) sensing has emerged as an alternative strategy for enhancing detection by amplifying the spectral response after mechanical transduction. At an $N$th-order EP, eigenvalues and eigenvectors simultaneously coalesce \cite{chen2017exceptional,hodaei2017enhanced,miri2019exceptional}, giving rise to a fractional-power response, \(\Delta\omega \propto \epsilon^{1/N}\). This singular scaling converts weak perturbations into enlarged frequency splittings, fundamentally departing from the linear frequency-shift response of conventional resonant sensors \cite{zhang2024review} and enabling enhanced detection of small mechanical signals \cite{kononchuk2022exceptional,zhang2024exceptional,zhang2026cusp}.

Despite this promise, the practical implementation of EP-enhanced sensing in chip-scale mechanical systems remains fundamentally limited by the fragility of passively engineered EPs. Because the degeneracy is determined by fixed structural parameters, even small fabrication imperfections, electrostatic bias variations, or temperature fluctuations can shift the system away from the EP operating condition \cite{mortensen2018fluctuations,zhong2019sensing}. This challenge is particularly severe in MEMS devices, where dimensional variations and material-property fluctuations are unavoidable. Existing symmetry-based approaches do not naturally overcome this limitation. Parity-time (\(PT\)) symmetric EPs require precise gain-loss balance \cite{ozdemir2019parity, wang2023non, zhang2025gain}, whereas anti-\(PT\) symmetric implementations often rely on dissipative or effectively imaginary coupling mechanisms that are difficult to maintain in compact mechanical platforms \cite{zhang2019dynamically,feng2022harnessing,wu2023chip,zhang2024realizing}. Therefore, a central challenge for practical EP sensing is not merely creating EPs, but enabling EP operation to be dynamically restored as the underlying system parameters evolve. Anti-\(P\)-pseudo-Hermitian dynamics provide a promising pathway toward overcoming this limitation by enabling EP formation through effectively real nonreciprocal coupling \cite{wang2026physical, zhao2025realization}. Related electronic system has considered EP formation through nonreciprocal velocity-type coupling in gyrator-based circuit \cite{nikzamir2025exceptional}. In mechanical systems, such coupling can be synthesized through programmable displacement-dependent cross-modal feedback, transferring control of the EP condition from fixed structural parameters to digitally tunable feedback parameters. 

In this letter, we report theoretical characterization and experimental realization of anti-P-pseudo-Hermitian EP physics in a fabricated chip-scale MEMS platform with reconfigurable EP properties, establishing a new route toward controllable chip-scale non-Hermitian sensing. The device consists of two proof-mass-coupled microbeam resonators whose motions are capacitively measured, digitally processed, and electrostatically cross-fed to generate programmable nonreciprocal coupling. This feedback architecture enables EP initialization and restoration under different modal detunings after fabrication. Once configured at the EP, acceleration introduces opposite-sign differential perturbations into the two resonators, unfolding the degeneracy into an enhanced square-root frequency splitting. Experiments demonstrate EP formation, detuning-dependent EP reconfiguration, and enhanced acceleration readout beyond the linear resonant response. Modal linewidths analysis establish a quantitative criterion for the experimental identifiability of the splitting measurement with reduced-uncertainty. Furthermore, the measured spectra reveal a previously unexplored perturbation-channel selectivity: common-mode perturbations primarily produce a spectral-center shift, whereas the acceleration-induced differential channel governs the EP splitting. This separation suppresses leading-order false splitting from environmental perturbations and establishes digitally reconfigurable EPs as a robust platform for chip-scale non-Hermitian inertial sensing.

\begin{figure}
\includegraphics[width=\linewidth]{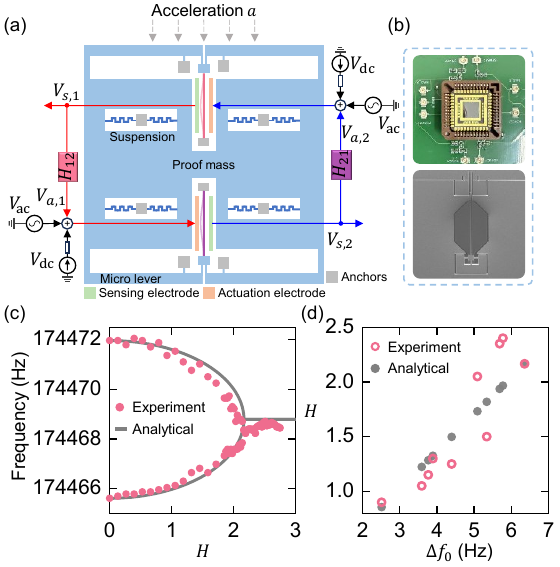}
\caption{Digitally reconfigurable EP MEMS accelerometer. (a) Schematic of the device. Each sensing electrode carries a dc bias voltage $V_{\rm dc}$ for capacitive motion-to-voltage transduction. An ac voltage $V_{\rm ac}$ is applied to the actuation electrodes for spectral excitation. (b) Fabricated MEMS chip integrated with a PCB and a micrograph of the microbeam resonator. (c) Measured resonance-frequency evolution with increasing feedback strength \(H\). (d) Extracted EP feedback strength for different initial frequency detunings.}
\label{Fig1}
\end{figure}

\textit{On-chip MEMS accelerometer with digitally reconfigurable EPs}. Figure~\ref{Fig1}(a) illustrates the architecture and operating principle of the resonant MEMS accelerometer. The device comprises a central proof mass suspended by compliant springs and mechanically coupled to two microbeam resonators through lever mechanisms. Each resonator is clamped at one end and connected to the proof mass at the other. An applied acceleration \(a\) displaces the proof mass and is converted by the levers into amplified axial forces of opposite sign in the two resonators. These tensile and compressive loads produce linear differential shifts in their resonance frequencies \cite{cui2019effective, wang2023decouple, zhu2025temperature}, which constitute the conventional sensing mechanism.

In this study, we augment the conventional accelerometer architecture with an active feedback network that realizes non-Hermitian dynamics through digitally synthesized nonreciprocal coupling between the two resonator modes. Each resonator incorporates independent parallel-plate capacitive sensing and electrostatic actuation electrodes. The beam-motion-induced voltage signals $V_{s,1}$ and $V_{s,2}$ are processed by the digital transfer functions $H_{12}$ and $H_{21}$. and are then fed back to the actuation electrode of the opposite resonator as $V_{a,1}=H_{12}V_{s,1}$ and $V_{a,2}=H_{21}V_{s,2}$.
The resulting feedback voltages generate electrostatic forces on the opposite resonators. Independent control of the two cross-feedback channels enables unequal forward and reverse coupling, thereby creating a digitally programmable nonreciprocal interaction between the two mechanical modes~\cite{chen2021realization, wu2023active, qian2026non}. By continuously tuning the feedback strength, the two eigenfrequencies and eigenvectors can be brought to coalescence, forming an EP. In passive EP structures, the degeneracy is fixed by the fabricated geometry and is therefore susceptible to dimensional mismatch and parameter drift. In contrast, the present platform places the EP condition under post-fabrication digital control. Fig.~\ref{Fig1}(b) shows the fabricated MEMS chip and microbeam resonator. Fabrication details and a full-chip micrograph are provided in Sec.~S4 of the Supplemental Material.

Figure~\ref{Fig1}(c) presents the experimental realization of the digitally controlled EP. The initial resonance branches at 174465.60 Hz and 174471.96 Hz are determined by fabrication and electrostatic biases. As \(H\) is increased, the two branches approach one another and coalesce at \(H_{\mathrm{EP}}\). In the experiments, we impose the reduced feedback condition \(H_{21}=-H_{12}=H\). The reconfigurability of the EP is further demonstrated in Fig.~\ref{Fig1}(d). For different initial frequency detunings $\Delta f_0$ introduced through independently electrostatic biases, spectral coalescence is restored by retuning $H$. These results establish the EP as a digitally reconfigurable rather than fabrication-fixed operating state. The observed deviations arise from the bias dependence of the electromechanical conversion. A detailed analysis of these deviations, stability considerations and experimental setup are provided in Secs.~S4 and S5 of the Supplemental Material.

To interpret these observations, we formulate an effective non-Hermitian two-mode model for the digitally coupled resonator dynamics. Each microbeam is described by an Euler--Bernoulli beam equation that includes the axial force transmitted from the proof mass under acceleration. The bias-induced electrostatic force, cross-feedback actuation force, and external ac excitation are incorporated into the generalized electrostatic force \(Q_{e,j}\). For the \(j\)-th resonator, the modal projection gives
\begin{equation}
\int_{0}^{L_j}
\phi_j(x)
\left[
\rho A \ddot{w}_j
+
EI w_j^{''''}
-
N_j(a) w_j^{''}
\right]
dx
=
Q_{e,j}.
\label{eq:projected_beam_equation}
\end{equation}
Here, the transverse displacement of the \(j\)-th resonator is approximated as $w_j(x,t)=\phi_j(x)q_j(t)$, where $\phi_j(x)$ is the target mode shape and $q_j(t)$ is the modal coordinate. The acceleration-induced axial force is written as \(N_j(a)=s_j\eta a\), where \(a\) is the applied acceleration, \(\eta\) is the acceleration-to-force conversion coefficient, and \(s_j=\pm1\) distinguishes tensile and compressive axial modulation. In the absence of external ac excitation, the two-mode dynamics can be written as an effective eigenvalue problem $\mathbf H\mathbf{q}=\lambda \mathbf{q}$, where $\lambda=\omega^2$ and $\mathbf{q}$ is the modal amplitude eigenvector, and the dynamics matrix is
\begin{equation}
\mathbf H(a)=\begin{bmatrix}
\omega_1^2 & \Lambda_{21}\\
\Lambda_{12} & \omega_2^2
\end{bmatrix}+\begin{bmatrix}
+\alpha_1  a & 0\\
0 & -\alpha_2  a
\end{bmatrix},
\end{equation}
where $\Lambda_{21}=P_{1}H_{21}$ and $\Lambda_{12}=P_{2}H_{12}$ denote the effective cross-modal coupling coefficients, and $P_{1,2}$ are real coefficients with identical signs, representing the electromechanical conversion coefficient from feedback voltage to modal coupling force, and $\alpha_j$ is the mass-normalized acceleration-to-modal-stiffness coefficient. At zero acceleration, \(\mathbf H(0)\) can be decomposed into a trace part and a traceless part as $\mathbf H(0)=\Omega_{\mathrm c}^2\mathbf I+\widetilde{\mathbf H}_0$. The trace part \(\Omega_{\mathrm c}^2\mathbf I\) only determines the overall location of the eigenvalue, and the symmetry-constrained EP behavior is fully governed by the traceless matrix $\widetilde{\mathbf H}_0$, which satisfies the anti-\(P\)-pseudo-Hermitian symmetry $\widetilde{\mathbf H}_0^\dagger=-\text{P}\widetilde{\mathbf H}_0\text{P}^{-1}$. The detailed derivation, from modal projection and feedback coupling to symmetry analysis, is provided in Sec.~S2 of the Supplemental Material. The corresponding eigenvalues are
\begin{equation}
\lambda_{\pm}(a)
=
\Omega_{\mathrm c}^2+\alpha_{\mathrm c}a
\pm
\sqrt{
\left(
\Omega_{\mathrm d}^2+\alpha_{\mathrm d}a
\right)^2
+
\Lambda_{12}\Lambda_{21}
},
\label{eq:eigenvalues}
\end{equation}
where $\Omega_{\mathrm c}^2=(\omega_1^2+\omega_2^2)/2$, $\Omega_{\mathrm d}^2=(\omega_1^2-\omega_2^2)/2$, $\alpha_{\mathrm c}=(\alpha_1-\alpha_2)/2$ and $\alpha_{\mathrm d}=(\alpha_1+\alpha_2)/2$. At zero acceleration perturbation, the system reaches an EP when the square-root discriminant vanishes,
\begin{figure}[h]
\includegraphics[width=\linewidth]{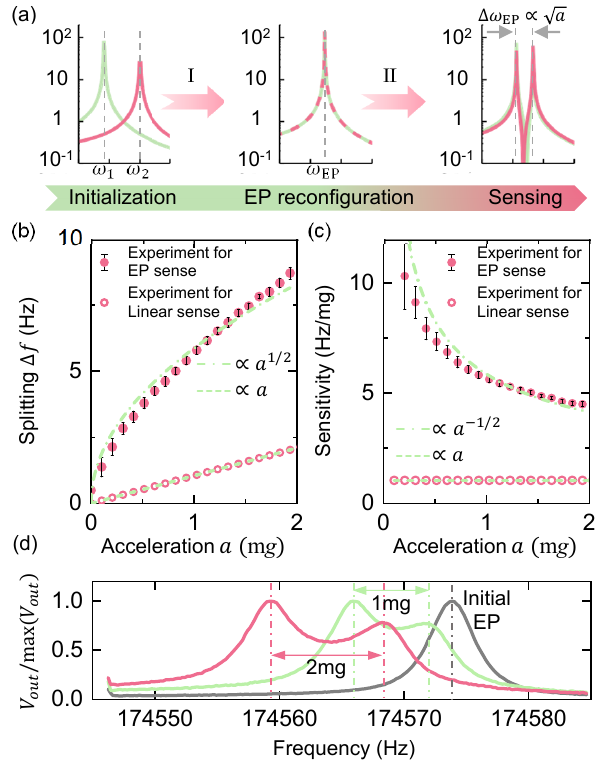}
\caption{
Experimental acceleration sensing and spectral shift at the digitally reconfigured EP. (a) Sensing protocol comprising EP initialization, reconfiguration, and splitting. (b) Mean frequency splitting \(\Delta f\) measured form three consecutive frequency sweeps at each acceleration \(a\). The gray diamond symbols indicate the linewidth threshold \((\Gamma_1+\Gamma_2)/2\). (c) Acceleration-dependent sensitivity \(S\). (d) Normalized output spectra ($V_{out}=(V_{a,1}+V_{a,2})/2$) at the initialized EP and under equivalent accelerations of \(1\,\mathrm{m}g\) and \(2\,\mathrm{m}g\).}
\label{Fig2}
\end{figure}
\begin{equation}
\left(\Omega_{\mathrm d}^2\right)^2
+
\Lambda_{12}\Lambda_{21}
=
0,
\label{eq:EP_condition_zero_acceleration}
\end{equation}
which indicates both eigenvalues and eigenvectors coalesce at \(\lambda_{\mathrm{EP}}=\Omega_{\mathrm c}^2\). Eq.~\eqref{eq:EP_condition_zero_acceleration} demonstrates that the EP condition is not fixed solely by passive modal detuning $\Omega_{\mathrm d}^2$. Instead, it is also controlled digitally through the coupling product \(\Lambda_{12}\Lambda_{21}\). Substituting the EP condition Eq.~\eqref{eq:EP_condition_zero_acceleration} into the eigenvalues Eq.~\eqref{eq:eigenvalues}, the acceleration-induced eigenvalue splitting near the EP can be approximated as
\begin{equation}
\Delta\lambda
=
\lambda_+-\lambda_-
\approx
2\sqrt{
2\Omega_{\mathrm d}^2\alpha_{\mathrm d}a
}.
\label{eq:eigenvalue splitting}
\end{equation}
This square-root dependence provides an enhanced sensing response beyond the conventional resonant MEMS accelerometer. Since $\lambda=\omega^2$, the corresponding resonance-frequency splitting follows the same square-root dependence, $\Delta f\propto\sqrt{a}$ (A detailed derivation is provided in Sec.~S2 of the Supplemental Material).

\textit{Acceleration sensing}. Having established the digitally controlled EP and its perturbation mechanism, we next demonstrate its application to acceleration sensing using the protocol summarized in Fig.~\ref{Fig2}(a). 
Before each measurement, the EP is initialized by tuning $H$ to $H_{\mathrm{EP}}$, which is then held fixed throughout sensing. The selected acceleration polarity unfolds the EP through the differential perturbation, producing an enhanced square-root real frequency splitting. The opposite polarity will produce an imaginary-frequency splitting \cite{zhao2024exceptional, kononchuk2020orientation}, and could induce dynamical instability. Thus, the current implementation functions as a single-polarity high-sensitivity sensor. Bidirectional sensing may require paired elements or extended nonlinear EP sensing \cite{nikzamir2022highly, bai2023nonlinear, zheng2025noise}.

Figure~\ref{Fig2}(b) compares the acceleration-induced spectral response of the digitally reconfigured EP accelerometer with that of the conventional linear resonant sensing mechanism. A calibrated electrostatic force applied to the proof mass emulates the acceleration input, as detailed in Sec.~S4 of the Supplemental Material. Three consecutive frequency sweeps at each acceleration provide the mean splitting and its standard deviation. The EP response follows the predicted square-root dependence, whereas the conventional configuration exhibits an approximately linear response. Following the modal linewidth-based criterion \cite{chen2017exceptional}, the enhanced EP response becomes a reliably measurable splitting when \(\Delta f>(\Gamma_1+\Gamma_2)/2\), where \(\Gamma_1\) and \(\Gamma_2\) are the linewidths obtained by fitting the complex responses of \(V_{a,1}\) and \(V_{a,2}\) to a two-pole model \cite{petersan1998measurement, probst2015efficient, fladung2003application} detailed in Sec.~S5 of the Supplemental Material. As shown in Fig.~\ref{Fig2}(b), the condition is satisfied at approximately \(0.4\,\mathrm{mg}\), above which spectral overlap is reduced and the measurement uncertainty decreases markedly. This experimental result demonstrates that the digitally reconfigured EP transforms weak inertial perturbations into enlarged spectral responses.


This enhancement is further quantified by the acceleration-dependent sensitivity \(S=\partial \Delta f/\partial a\) in Fig.~\ref{Fig2}(c). The conventional resonant accelerometer exhibits an approximately constant sensitivity of \(1.047~\mathrm{Hz/mg}\), whereas the nominal EP sensitivity increases toward small acceleration and exceeds \(8~\mathrm{Hz/mg}\) below \(0.4~\mathrm{mg}\). At smaller accelerations, however, the reduced splitting and increased spectral overlap increase the measurement uncertainty. The linewidth criterion thus establishes the experimentally resolvable regime of the EP-enhanced response and provides a measurement-based assessment of its usable sensitivity.


\textit{Spectral evolution during acceleration sensing}. Figure~\ref{Fig2}(d) presents the measured normalized output spectra during acceleration sensing, revealing the evolution of the EP response beyond the conventional splitting picture. At the initialized EP, the two resonant modes coalesce into a single spectral peak. Upon applying an acceleration, the EP is unfolded and two distinct resonance peaks emerge, with increasing acceleration producing progressively larger frequency separation. Interestingly, in contrast to previous EP-sensing implementations where the two split resonance peaks are expected to evolve symmetrically around the original EP frequency \cite{wiersig2020review,geng2021discrepancy,hokmabadi2019non}, the measured spectra exhibit an additional shift of the spectral center. Despite this unexpected frequency-center shift, the extracted peak splitting remains accurately described by the EP-enhanced sensing response, indicating that the observed shift does not contribute to the differential sensing signal.

The coexistence of enhanced frequency splitting and spectral-center shift reveals an important feature of practical EP-based sensing: perturbations affecting the two resonators may not contribute equivalently to the EP splitting channel. Instead, they can produce a collective shift of the spectrum while preserving the differential mode splitting responsible for acceleration detection. This observation motivates the following analysis to identify the physical origin of the spectral-center shift and to establish whether such shift-inducing perturbations can generate spurious EP splitting signals.

\textit{Separation of spectral-center shift and differential splitting}. To elucidate the origin of the simultaneous spectral-center shift and acceleration-induced splitting observed in Fig.~\ref{Fig2}(d), we decompose perturbations around the initialized EP into common-mode and differential components. As established above, acceleration acts through the differential channel and unfolds the EP, producing the enhanced frequency splitting. In contrast, environmental perturbations that modify the two resonators simultaneously can introduce a common-mode perturbation, shifting the overall resonance frequencies without necessarily contributing to the differential splitting response. 

We distinguish three possible origins of the common-mode shift: residual differential imbalance, electrostatic-bias-induced shifts, and slow thermal equilibration. As detailed in Sec.~S5 of the Supplemental Material, the analysis identifies slow thermal equilibration as the dominant contribution. Its effect is modeled through the temperature-dependent Young’s modulus of silicon\cite{hopcroft2010young} as $E(T)=E_0(1+\alpha_T\Delta T)$, where $E_0$ is the Young's modulus at the reference temperature, $\Delta T$ is temperature variation and $\alpha_T$ is the temperature coefficient of elasticity. Accordingly, this temperature dependence is incorporated as a diagonal perturbation of the effective dynamic matrix, which gives
\begin{equation}
\begin{aligned}
\mathbf H(a,\Delta T)
&=
\begin{bmatrix}
\omega_1^2(1+\alpha_T\Delta T) & \Lambda_{21}\\
\Lambda_{12} & \omega_2^2(1+\alpha_T\Delta T)
\end{bmatrix} \\
&\quad+
\begin{bmatrix}
+\alpha_1 a & 0\\
0 & -\alpha_2 a
\end{bmatrix}.
\end{aligned}
\label{eq:H_acc_temp}
\end{equation}
Near the initialized EP, since \(|\alpha_T\Delta T|\ll 1\) and the acceleration-induced perturbation is weak, the eigenvalues can be expanded perturbatively about the EP condition. Retaining the leading-order terms gives
\begin{equation}
\lambda_\pm(a,\Delta T)
\approx
(1+\alpha_T\Delta T)\Omega_c^2
\pm
\sqrt{2\Omega_d^2\alpha_d a}.
\label{eq:eigenvalues_temp}
\end{equation}
with the detailed derivation provided in Sec.~S2 of the Supplemental Material. This leading-order expression explicitly separates the effects of common-mode and differential perturbations. The temperature-induced stiffness variation contributes primarily to the collective shift of the spectral center through the first term. In contrast, the acceleration-induced differential perturbation determines the eigenvalue splitting through the square-root term. Therefore, under the present parameter range and to leading order, the splitting obtained from the difference between the two eigenvalues in Eq.~\eqref{eq:eigenvalues_temp}, is dominated by the acceleration-induced differential perturbation and remains decoupled from the common-mode temperature-induced frequency shift.
\begin{figure}
\includegraphics[width=\linewidth]{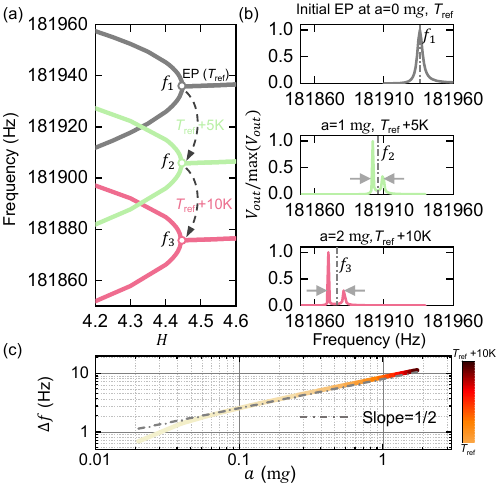}
\caption{Device-level simulation of center-frequency shift and acceleration-induced splitting. (a) Spectral evolution with feedback strength \(H\) at different temperatures. (b) Representative spectra under simultaneous temperature variation and acceleration input. (c) Frequency splitting \(\Delta f\) under simultaneous acceleration input and temperature variation. }
\label{Fig3}
\end{figure}

We further investigate the device-level manifestation of the perturbation-channel separation using full-field multiphysics simulations with temperature-dependent silicon material properties (The details are provided in Sec.~S3 of the Supplemental Material). Taking room temperature, \(T_{\mathrm{ref}}=293.15~\mathrm{K}\), as the reference state, we first tune the feedback parameter \(H\) to initialize the system at an EP. Figure~\ref{Fig3}(a) shows that increasing the temperature to \(T_{\mathrm{ref}}+5~\mathrm{K}\) and \(T_{\mathrm{ref}}+10~\mathrm{K}\) shifts the EP center frequency from \(f_1\) to \(f_2\) and \(f_3\), respectively. This spectral-center shift originates from the temperature-dependent modification of the effective stiffness of the silicon resonators and provides direct evidence of the common-mode perturbation mechanism predicted by the analytical model.

Importantly, despite the temperature-induced shift of the EP frequency, the feedback parameter required to establish the EP remains nearly unchanged over the investigated temperature range. This indicates that temperature variation primarily produces a collective shift of the spectral center rather than a significant distortion of the non-Hermitian operating state. Therefore, the digitally reconfigured EP maintains its functionality under common-mode environmental perturbations, supporting the robustness of the proposed sensing strategy.

In practical inertial sensing, environmental perturbations such as temperature variations may occur simultaneously with the acceleration signal. We therefore investigate this combined perturbation scenario in Fig.~\ref{Fig3}(b). At \(T_{\mathrm{ref}}\) and \(a=0\), the spectrum shows a single coalesced peak at the EP center frequency \(f_1\), corresponding to the initialized EP in Fig.~\ref{Fig3}(a). When an acceleration of \(1~\mathrm{mg}\) is applied simultaneously with the temperature increase to \(T_{\mathrm{ref}}+5~\mathrm{K}\), the spectrum splits around the shifted center frequency \(f_2\). With \(a=2~\mathrm{mg}\) and \(T=T_{\mathrm{ref}}+10~\mathrm{K}\), a larger splitting is observed around the further shifted center frequency \(f_3\). These results demonstrate the coexistence of common-mode spectral shift and differential EP splitting under simultaneous environmental and inertial perturbations.

Figure~\ref{Fig3}(c) further quantifies the acceleration-induced splitting while the temperature is continuously varied from \(T_{\mathrm{ref}}\) to \(T_{\mathrm{ref}}+10~\mathrm{K}\). 
Despite the temperature-induced shift of the spectral center, the extracted splitting \(\Delta f\) maintains the characteristic square-root dependence on acceleration, exhibiting a slope of \(1/2\) in the log-log representation. These full-field simulations provide device-level validation of the perturbation-channel separation predicted by the effective non-Hermitian model: temperature variation primarily introduces a common-mode shift of the EP spectrum, whereas the measured splitting remains controlled by the acceleration-induced differential perturbation and preserves the expected EP-enhanced scaling.

This mechanism explains the experimentally observed coexistence of spectral-center shift and acceleration-induced splitting in Fig.~\ref{Fig2}(d), revealing a practical advantage of the reconfigured EP platform: the sensing output based on frequency splitting remains robust against leading-order common-mode environmental perturbations. Such perturbation-selective sensing provides a pathway toward reliable chip-scale inertial measurements under realistic operating conditions. Future controlled-temperature experiments will further quantify the ultimate thermal stability limit of the proposed EP accelerometer.

\textit{Conclusion}. EP-enhanced sensing has been fundamentally limited by the fragility of passively engineered EPs, whose operating conditions are fixed and are easily disrupted by unavoidable environmental perturbations. Here, we overcome this limitation by demonstrating an on-chip MEMS accelerometer based on digitally reconfigurable EPs governed by anti-\(P\)-pseudo-Hermitian dynamics. Through programmable cross-modal feedback, the EP condition is transferred from immutable structural parameters to tunable digital control parameters, enabling post-fabrication EP initialization and restoration under different modal detunings. More broadly, extending to additional modes provides a systematic pathway toward reconfigurable higher-order EPs.

We further establish an end-to-end integration of reconfigurable EP physics with calibrated inertial transduction in a chip-scale MEMS device, completing the chain from physical acceleration to enhanced spectral splitting and electrical readout. The device produces a nearly order of magnitude enhancement in sensitivity over conventional linear resonant sensing in the weak-acceleration regime. Moreover, we uncover previously unexplored perturbation-channel selectivity of EP sensing: common-mode environmental perturbations primarily induce spectral-center shifts, whereas the extracted splitting remains governed by the differential acceleration channel to leading order. This intrinsic separation between spectral shift and sensing response provides robustness against environmental fluctuations and establishes digitally programmable EPs as a promising platform for future fully integrated, chip-scale non-Hermitian sensing \cite{wiersig2026future}.
\begin{acknowledgments}
The authors thank Wuhao Yang, Zhaoyang Zhai, Zheng Wang, and Jie Gu for their insightful discussions and constructive analysis regarding the experiments. G.L.H acknowledges support from the National Natural Science Foundation of China (Grant No. W25310036). X.D.Z acknowledges support from the Young Scientists Fund of the National Natural Science Foundation of China (Grant No. 62504229) and the Shandong Provincial Natural Science Foundation (Grant No. ZR2024ZD08).
\end{acknowledgments}

\bibliography{apssamp}

@article{zhang2024review,
  title={A review on MEMS silicon resonant accelerometers},
  author={Zhang, Zhao and Zhang, Hemin and Hao, Yongcun and Chang, Honglong},
  journal={J. Microelectromech. Syst.},
  volume={33},
  number={2},
  pages={174--208},
  year={2024},
  publisher={IEEE}
}

@article{chen2017exceptional,
  title={Exceptional points enhance sensing in an optical microcavity},
  author={Chen, Weijian and Kaya {\"O}zdemir, {\c{S}}ahin and Zhao, Guangming and Wiersig, Jan and Yang, Lan},
  journal={Nature},
  volume={548},
  number={7666},
  pages={192--196},
  year={2017},
  publisher={Nature Publishing Group UK London}
}

@article{hodaei2017enhanced,
  title={Enhanced sensitivity at higher-order exceptional points},
  author={Hodaei, Hossein and Hassan, Absar U and Wittek, Steffen and Garcia-Gracia, Hipolito and El-Ganainy, Ramy and Christodoulides, Demetrios N and Khajavikhan, Mercedeh},
  journal={Nature},
  volume={548},
  number={7666},
  pages={187--191},
  year={2017},
  publisher={Nature Publishing Group UK London}
}

@article{miri2019exceptional,
  title={Exceptional points in optics and photonics},
  author={Miri, Mohammad-Ali and Alu, Andrea},
  journal={Science},
  volume={363},
  number={6422},
  pages={eaar7709},
  year={2019},
  publisher={American Association for the Advancement of Science}
}

@article{kononchuk2022exceptional,
  title={Exceptional-point-based accelerometers with enhanced signal-to-noise ratio},
  author={Kononchuk, Rodion and Cai, Jizhe and Ellis, Fred and Thevamaran, Ramathasan and Kottos, Tsampikos},
  journal={Nature},
  volume={607},
  number={7920},
  pages={697--702},
  year={2022},
  publisher={Nature Publishing Group UK London}
}

@article{zhang2024exceptional,
  title={Exceptional points enhance sensing in silicon micromechanical resonators},
  author={Zhang, Man-Na and Dong, Lei and Wang, Li-Feng and Huang, Qing-An},
  journal={Microsyst. Nanoeng.},
  volume={10},
  number={1},
  pages={12},
  year={2024},
  publisher={Nature Publishing Group UK London}
}

@article{zhang2026cusp,
  title={Cusp-singularity-enhanced Coriolis effect for sensitive chip-scale gyroscopes},
  author={Zhang, Sen and Xiao, Dingbang and Wang, Fei and Huang, Ran and Yu, Lei and Zhou, Ning and He, Kaixuan and Wu, Xuezhong and Nori, Franco and Jing, Hui and others},
  journal={Nature},
  volume={653},
  number={8115},
  pages={700--706},
  year={2026},
  publisher={Nature Publishing Group UK London}
}

@article{mortensen2018fluctuations,
  title={Fluctuations and noise-limited sensing near the exceptional point of parity-time-symmetric resonator systems},
  author={Mortensen, N Asger and Gon{\c{c}}alves, PAD and Khajavikhan, Mercedeh and Christodoulides, Demetrios N and Tserkezis, Christos and Wolff, Christian},
  journal={Optica},
  volume={5},
  number={10},
  pages={1342--1346},
  year={2018},
  publisher={Optical Society of America}
}

@article{zhong2019sensing,
  title={Sensing with exceptional surfaces in order to combine sensitivity with robustness},
  author={Zhong, Q and Ren, Jinhan and Khajavikhan, Mercedeh and Christodoulides, Demetrios N and {\"O}zdemir, {\c{S}}K and El-Ganainy, Ramy},
  journal={Phys. Rev. Lett.},
  volume={122},
  number={15},
  pages={153902},
  year={2019},
  publisher={APS}
}

@article{wang2023non,
  title={Non-Hermitian photonic lattices: tutorial},
  author={Wang, Qiang and Chong, YD},
  journal={J. Opt. Soc. Am. B},
  volume={40},
  number={6},
  pages={1443--1466},
  year={2023},
  publisher={Optica Publishing Group}
}

@article{ozdemir2019parity,
  title={Parity--time symmetry and exceptional points in photonics},
  author={{\"O}zdemir, {\c{S}}ahin Kaya and Rotter, Stefan and Nori, Franco and Yang, Lan},
  journal={Nat. Mater.},
  volume={18},
  number={8},
  pages={783--798},
  year={2019},
  publisher={Nature Publishing Group UK London}
}

@article{zhang2025gain,
  title={Gain--loss coupled systems},
  author={Zhang, Chunlei and Kim, Mun and Zhang, Yi-Hui and Wang, Yi-Pu and Trivedi, Deepanshu and Krasnok, Alex and Wang, Jianbo and Isleifson, Dustin and Roshko, Roy and Hu, Can-Ming},
  journal={APL Quantum},
  volume={2},
  number={1},
  pages={011501},
  year={2025},
  publisher={AIP Publishing}
}

@article{zhang2019dynamically,
  title={Dynamically encircling an exceptional point in anti-parity-time symmetric systems: asymmetric mode switching for symmetry-broken modes},
  author={Zhang, Xu-Lin and Jiang, Tianshu and Chan, Che Ting},
  journal={Light Sci. Appl.},
  volume={8},
  number={1},
  pages={88},
  year={2019},
  publisher={Nature Publishing Group UK London},
doi = {doi:10.1038/s41377-019-0200-8}
}

@article{feng2022harnessing,
  title={Harnessing dynamical encircling of an exceptional point in anti-PT-symmetric integrated photonic systems},
  author={Feng, Ziyao and Sun, Xiankai},
  journal={Phys. Rev. Lett.},
  volume={129},
  number={27},
  pages={273601},
  year={2022},
  publisher={APS}
}

@article{wu2023chip,
  title={On-chip mechanical exceptional points based on an optomechanical zipper cavity},
  author={Wu, Ning and Cui, Kaiyu and Xu, Qiancheng and Feng, Xue and Liu, Fang and Zhang, Wei and Huang, Yidong},
  journal={Sci. Adv.},
  volume={9},
  number={3},
  pages={eabp8892},
  year={2023},
  publisher={American Association for the Advancement of Science}
}

@article{zhang2024realizing,
  title={Realizing exceptional points by floquet dissipative couplings in thermal atoms},
  author={Zhang, Zimo and Zhang, Fengbo and Xu, Zhongxiao and Hu, Ying and Bao, Han and Shen, Heng},
  journal={Phys. Rev. Lett.},
  volume={133},
  number={13},
  pages={133601},
  year={2024},
  publisher={APS}
}

@article{wang2026physical,
  title={Physical Realization of an Anti-P-Pseudo-Hermitian Mechanical System},
  author={Wang, Yanzheng and Zhao, Jianlei and Wu, Qian and Zhou, Xiaoming and Jiang, Heng and Chen, Weiqiu and Wang, Mu and Huang, Guoliang},
  journal={Phys. Rev. Lett.},
  volume={136},
  number={9},
  pages={096101},
  year={2026},
  publisher={APS}
}

@article{zhao2025realization,
  title={Realization of Higher-Order Exceptional Points in Anti-P-Pseudo-Hermitian Mechanical System},
  author={Zhao, Jianlei and Qian, Honghua and Wang, Yanzheng and Zhu, Rui and Huang, Guoliang},
  journal={J. Appl. Mech.},
  volume={92},
  number={12},
  pages={121007},
  year={2025},
  publisher={American Society of Mechanical Engineers}
}

@article{wiersig2020review,
  title={Review of exceptional point-based sensors},
  author={Wiersig, Jan},
  journal={Photonics Res.},
  volume={8},
  number={9},
  pages={1457--1467},
  year={2020},
  publisher={OSA}
}

@article{geng2021discrepancy,
  title={Discrepancy between transmission spectrum splitting and eigenvalue splitting: a reexamination on exceptional point-based sensors},
  author={Geng, Qi and Zhu, Ka-Di},
  journal={Photonics Res.},
  volume={9},
  number={8},
  pages={1645--1649},
  year={2021},
  publisher={Chinese Laser Press and Optical Society of America}
}

@article{hokmabadi2019non,
  title={Non-Hermitian ring laser gyroscopes with enhanced Sagnac sensitivity},
  author={Hokmabadi, Mohammad P and Schumer, Alexander and Christodoulides, Demetrios N and Khajavikhan, Mercedeh},
  journal={Nature},
  volume={576},
  number={7785},
  pages={70--74},
  year={2019},
  publisher={Nature Publishing Group UK London}
}

@article{hopcroft2010young,
  title={What is the Young's Modulus of Silicon?},
  author={Hopcroft, Matthew A and Nix, William D and Kenny, Thomas W},
  journal={J. Microelectromech. Syst.},
  volume={19},
  number={2},
  pages={229--238},
  year={2010},
  publisher={IEEE}
}

@article{zhu2025temperature,
  title={Temperature drift suppression and measurement dead zone elimination in differential MEMS resonant accelerometers using dual-mode operating method},
  author={Zhu, Bingchen and Wang, Zheng and Ma, Liangbo and Zhai, Zhaoyang and Wang, Kunfeng and Yang, Wuhao and Bie, Xiaorui and Zou, Xudong},
  journal={Microsyst. Nanoeng.},
  volume={11},
  number={1},
  pages={201},
  year={2025},
  publisher={Nature Publishing Group UK London}
}

@article{wang2023decouple,
  title={A decouple-decomposition noise analysis model for closed-loop mode-localized tilt sensors},
  author={Wang, Kunfeng and Xiong, XingYin and Wang, Zheng and Ma, Liangbo and Wang, BoWen and Yang, WuHao and Bie, Xiaorui and Li, ZhiTian and Zou, XuDong},
  journal={Microsyst. Nanoeng.},
  volume={9},
  number={1},
  pages={157},
  year={2023},
  publisher={Nature Publishing Group UK London}
}

@article{chen2021realization,
  title={Realization of active metamaterials with odd micropolar elasticity},
  author={Chen, Yangyang and Li, Xiaopeng and Scheibner, Colin and Vitelli, Vincenzo and Huang, Guoliang},
  journal={Nat. Commun.},
  volume={12},
  number={1},
  pages={5935},
  year={2021},
  publisher={Nature Publishing Group UK London}
}

@article{qian2026non,
  title={Non-Hermitian Elastic Metabeams with Nonlinear and Nonlocal Coupling: Physical Realization and Topological Wave Manipulation},
  author={Qian, Honghua and Chen, Jiaji and Wang, Shaoyun and Shao, Nan and Liu, Ke and Huang, Guoliang},
  journal={Adv. Funct. Mater.},
  volume={36},
  number={17},
  pages={e18194},
  year={2026},
  publisher={Wiley Online Library}
}

@article{wu2023active,
  title={Active metamaterials for realizing odd mass density},
  author={Wu, Qian and Xu, Xianchen and Qian, Honghua and Wang, Shaoyun and Zhu, Rui and Yan, Zheng and Ma, Hongbin and Chen, Yangyang and Huang, Guoliang},
  journal={Proc. Natl. Acad. Sci. U.S.A.},
  volume={120},
  number={21},
  pages={e2209829120},
  year={2023},
  publisher={National Academy of Sciences}
}

@article{nikzamir2025exceptional,
  title={Exceptional points in a gyrator-based circuit and high-sensitivity oscillator for nonlinear applications},
  author={Nikzamir, Alireza and Rouhi, Kasra and Figotin, Alexander and Capolino, Filippo},
  journal={Phys. Rev. Appl.},
  volume={24},
  number={4},
  pages={044054},
  year={2025},
  publisher={APS}
}

@article{wiersig2026future,
  title={The future of electronic sensors based on exceptional points},
  author={Wiersig, Jan},
  journal={Nat. Electron.},
  volume={9},
  number={},
  pages={453},
  year={2026},
  publisher={Nature Publishing Group UK London}
}

@article{zhao2024exceptional,
  title={Exceptional points induced by unidirectional coupling in electronic circuits},
  author={Zhao, Wenzheng and Zhang, Yeang and Gao, Zixuan and Peng, Delong and Kou, Jun-long and Lu, Yan-qing and El-Ganainy, Ramy and {\"O}zdemir, {\c{S}}ahin K and Zhong, Qi},
  journal={Nat. Commun.},
  volume={15},
  number={1},
  pages={9907},
  year={2024},
  publisher={Nature Publishing Group UK London}
}

@article{kononchuk2020orientation,
  title={Orientation-sensed optomechanical accelerometers based on exceptional points},
  author={Kononchuk, Rodion and Kottos, Tsampikos},
  journal={Phys. Rev. Research},
  volume={2},
  number={2},
  pages={023252},
  year={2020},
  publisher={APS}
}

@article{cui2019effective,
  title={Effective bias warm-up time reduction for MEMS gyroscopes based on active suppression of the coupling stiffness},
  author={Cui, Jian and Zhao, Qiancheng and Yan, Guizhen},
  journal={Microsyst. Nanoeng.},
  volume={5},
  number={1},
  pages={18},
  year={2019},
  publisher={Nature Publishing Group UK London}
}

@article{probst2015efficient,
  title={Efficient and robust analysis of complex scattering data under noise in microwave resonators},
  author={Probst, Sebastian and Song, FB and Bushev, Pavel A and Ustinov, Alexey V and Weides, Martin},
  journal={Rev. Sci. Instrum.},
  volume={86},
  number={2},
  pages={024706},
  year={2015},
  publisher={AIP Publishing}
}

@article{petersan1998measurement,
  title={Measurement of resonant frequency and quality factor of microwave resonators: Comparison of methods},
  author={Petersan, Paul J and Anlage, Steven M},
  journal={J. Appl. Phys.},
  volume={84},
  number={6},
  pages={3392--3402},
  year={1998},
  publisher={American Institute of Physics}
}

@article{fladung2003application,
  title={Application of a generalized residual model to frequency domain modal parameter estimation},
  author={Fladung, William A and Phillips, Allyn W and Allemang, Randall J},
  journal={J. Sound Vib.},
  volume={262},
  number={3},
  pages={677--705},
  year={2003},
  publisher={Elsevier}
}

@article{nikzamir2022highly,
  title={Highly sensitive coupled oscillator based on an exceptional point of degeneracy and nonlinearity},
  author={Nikzamir, Alireza and Capolino, Filippo},
  journal={Phys. Rev. Appl.},
  volume={18},
  number={5},
  pages={054059},
  year={2022},
  publisher={APS}
}

@article{bai2023nonlinear,
  title={Nonlinear exceptional points with a complete basis in dynamics},
  author={Bai, Kai and Li, Jia-Zheng and Liu, Tian-Rui and Fang, Liang and Wan, Duanduan and Xiao, Meng},
  journal={Phys. Rev. Lett.},
  volume={130},
  number={26},
  pages={266901},
  year={2023},
  publisher={APS}
}

@article{zheng2025noise,
  title={Noise constraints for nonlinear exceptional point sensing},
  author={Zheng, Xu and Chong, Yi Dong},
  journal={Phys. Rev. Lett.},
  volume={134},
  number={13},
  pages={133801},
  year={2025},
  publisher={APS}
}

\end{document}